\documentclass[prd,twocolumn,fleqn,showpacs,showkeys,amsmath]{revtex4}

\usepackage{amsfonts}
\usepackage{graphicx}
\usepackage{amssymb}
\usepackage{color}
\usepackage{amsmath}

\newcommand{\rme}{\mathrm{e}}
\newcommand{\rmi}{\mathrm{i}}
\newcommand{\rmd}{\mathrm{d}}

\renewcommand{\qquad}{\hspace*{25pt}}
\newcommand{\Tr}{\mathop{\mathrm{Tr}}\nolimits}

\begin{document}

\setcounter{page}{1}%

\title{The impact of the $SO(5)/SO(2)$ Stiefel sigma model on Zhang’s unified
model}

\author{A.M.~Gavrilik}
\email[e-mail: ]{omgavr@bitp.kyiv.ua; ORCID: 0000-0002-0485-0534}

\author{Yu.Yu.~Lunha}
\email[e-mail: ]{yuliia.lunha@bitp.kyiv.ua; ORCID: 0009-0005-0938-6645}

\author{A.V.~Nazarenko}
\email[e-mail: ]{nazarenko@bitp.kyiv.ua; ORCID: 0000-0002-6080-7426}

\affiliation{Bogolyubov Institute for Theoretical Physics of NAS of Ukraine, \\ 
14b, Metrolohichna Str., Kyiv 03143, Ukraine}%


\begin{abstract}
Herein, we study the common aspects of and distinctions between two models:
Zhang's $SO(5)$-based model unifying antiferromagnetism and superconductivity,
and the nonlinear sigma model (NLSM) on the real Stiefel manifold $SO(5)/SO(2)$.
The tetracritical (four-phase) regime and tetracritical behavior arising in
the Stiefel NLSM in $d=2+\epsilon$ dimensions are in focus. We study the main
properties of the different phases. To this end, we derive the quasiparticle
masses and use them to characterize the symmetry breaking in each phase, including
the mixed phase where the two orders coexist. We also stress that, unlike in
the Zhang model, the issue of electron-hole asymmetry, being of principal
importance for high-$T_c$ superconductivity, is inherently present in
the Stiefel NLSM. Quite remarkably, in the considered $SO(5)/SO(2)$ Stiefel NLSM,
the charge of carriers is of the proper sign. It is just opposite to that within
the ``partner'' $SO(5)/SO(3)$-valued Stiefel NLSM, which we also briefly mention,
although there is no tetracriticality in the latter. The most important virtue of
using the $SO(5)/SO(2)$ Stiefel NLSM for treating the concurrent
orderings---antiferromagnetism and superconductivity---is the natural and
unambiguous presence of tetracritical behavior, with a clear possibility of
their coexistence.
\end{abstract}


\maketitle

\section{Introduction}

Among the variety of nonlinear sigma models (NLSMs), i.e. the models of fields valued
in a compact Riemannian manifold $\cal M$ (usually taken as symmetric coset spaces $G/H$),
most popular and well studied are those that at the quantum level involve
single effective coupling constant, see~\cite{Pol,Brezin,Hough,Hikami} to cite a few.
In 
 the two-dimensional case, these NLSMs possess the remarkable property
of asymptotic freedom,
whereas for $d=2+\epsilon$, one encounters certain phase transitions
such as magnetic ordering 
in a Heisenberg ferromagnet~~\cite{Pol,Brezin} or the transition from
extended to localized states of electron 
when studying
the Anderson (de)localization problem~\cite{Hough,Hikami}.

There also exists a much less elaborated class of NLSMs, namely those with fields valued
in nonsymmetric (and, moreover, isotropy-reducible) coset spaces.
For instance, earlier it was shown that NLSMs with fields valued in the real Stiefel manifolds
(coset spaces $SO(N)/SO(N-k)$) possess some unusual properties (see~\cite{Gavr89,GN25}),
including a two-charge self-interaction character~\cite{Gavr89} and the possibility of
tetracritical behavior~\cite{GN25}.
In view of these peculiar features, it 
is of great interest to find and develop specific applications of
the Stiefel NLSMs, which is our main goal in this paper.

As a possible object of study, we consider the unified theory of antiferromagnetism and superconductivity
based on the symmetry group $SO(5)$, proposed and explored in the work of Zhang and in 
subsequent studies, see~\cite{Zh97,Hu01,Zh04,Hu-Zhang}. 
Though at the first stage there appeared some ambiguity between the bicritical and tetracritical
regimes of the theory~\cite{Hu01}, it was subsequently argued~\cite{Aharony01} that the latter
option is more probable and realistic.
It is worth mentioning 
that the story of tetracritical phenomena is a rather old one~\cite{Koster}
and concerns diverse fields of modern physics~\cite{Bir,San,b-h,Aharony}.

The critical behavior and phase structure of the NLSM on the real Stiefel manifold
$SO(5)/SO(2)$ are explored 
via its connection with Zhang's $SO(5)$-based model of competing
antiferromagnetic and superconducting orders.
The Stiefel model is characterized by two effective coupling constants,
which give rise to a tetracritical regime admitting, in particular, a phase
in which antiferromagnetic and superconducting orders coexist.

Reformulating the Stiefel model in more physical terms adapted to~\cite{Zh97},
we focus primarily on the vicinity of the tetracritical point,
the specific properties of the different phases, and the possible mixed phase
featuring the coexistence of antiferromagnetic and superconducting orders.
We also examine such an aspect as electron-hole asymmetry~\cite{Hirsch, Ghosh}, which is
not intrinsically incorporated into the Zhang model, but emerges naturally within
the framework of the Stiefel model.

The results obtained in this paper establish an important connection between the critical
and phase structure of Stiefel sigma models and the phenomenology of competing
antiferromagnetic and superconducting orders explored in Zhang's model.

The paper is built as follows. In Section 2, we sketch necessary details of the model.
In the next Section it is further developed using the concept of effective Lagrangian.
In Section 4, main results are obtained including quasiparticle masses and the properties of
phases stemming from those. Short discussion ends the paper.

\section{The Model}

The Euclidean action of our model
\begin{equation}\label{act}
S[U]=\int_0^\beta\rmd\tau\int\rmd^dx\,\mathcal{L}[U]
\end{equation}
involves an integration over imaginary time interval $\tau\in[0;\beta]$,
where $\beta=1/T$ is the inverse temperature, and describes
a Stiefel field $U(x,\tau)\in SO(5)/SO(2)$
satisfying the periodic boundary conditions
$U(x,\tau+\beta)=U(x,\tau)$.

The total Lagrangian density $\mathcal{L}[U]$ is constructed in several steps
from the Lagrangian density of the Stiefel model~\cite{GN25}:
\begin{eqnarray}
\mathcal{L}_{\text{St}}[U]&=&
\frac{\chi}{2} \Tr\left[\partial_\mu U^\top \partial_\mu U
+(\lambda-1)\partial_\mu U^\top UU^\top \partial_\mu U\right]
\nonumber\\
&=&\frac{\chi}{2} \Tr\big(\lambda\,\omega_0^\top \omega_0+F_0^\top F_0 \big)
\nonumber\\
&&+\frac{\chi}{2} \Tr\big(\lambda\,\omega_i^\top \omega_i
+F_i^\top F_i \big),
\end{eqnarray}
where we use the summation indexes $\mu=\overline{0,d}$ and $i=\overline{1,d}$,
the tangential fields $\omega_\mu=U^\top\partial_\mu U$ and $F_\mu=\Pi\partial_\mu U$,
and the projector $\Pi=I_5-UU^\top$ with the unit $n\times n$-matrix $I_n$.
The parameter $\chi$ denotes the stiffness  in analogy with~\cite{Zh97}.

Note that the effective coupling $t$ used in~\cite{Gavr89,GN25}, being of geometric nature
(it describes the running homothety of metrics), in other concrete physical applications of
NLSM may also embody effective temperature of Heisenberg ferromagnets as in~\cite{Pol,Brezin},
or running conductance in the Anderson (de)localization problem~\cite{Hough,Hikami}.
The anisotropy coupling $\lambda$ is of pure geometric origin, unlike the
``ad hoc'' anisotropy exploited in~\cite{H-V}.

To generalize Zhang's $SO(5)$ model~\cite{Zh97} to the Stiefel field
$U=(\vec{u}_1, \vec{u}_2, \vec{u}_3)$ composed of three orthonormal
five-vectors, we identify $\vec{u}_1=(U_{a,1})$ ($a=1,\dots,5$) as the
\textit{superspin}. Introducing the chemical potential $\mu_e$ purely along
this superspin sector via the projected covariant time derivative,
\begin{equation}\label{Der0}
\partial_0 U \to \partial_0 U - \rmi \mu_e A_0 U P_1,
\end{equation}
with the column selector $P_1=\text{diag}(1,0,0)$ and matrix
\begin{equation}
A_0=\text{diag}(O_3,h),\qquad
h=\left(\begin{array}{rr} 0 & 1 \\ -1 & 0 \end{array}\right)\in \frak{o}(2),
\end{equation}
yields the additional Lagrangian term
\begin{eqnarray}
\mathcal{L}_\text{gauge}&=&-\rmi\lambda\,\mu_e\chi S
-\rmi\mu_e\chi Q-\frac{\lambda\chi}{2}\,\mu_e^2\,\Tr\big(Y^\top Y\big)-
\nonumber\\
&&
-\frac{\chi}{2}\,\mu_e^2\,\Tr\big(X^\top\Pi X\big),
\end{eqnarray}
where $X\equiv A_0 U P_1$ and $Y\equiv U^\top X$,
and the ``spin'' $S$ and ``charge'' $Q$ are defined as
\begin{equation}
S\equiv\Tr\big(\omega_0^\top Y), \qquad
Q\equiv\Tr\big(F_0^\top\Pi X\big).
\end{equation}

The resulting interaction terms show that the fourth and fifth components
of the superspin $\vec{u}_1$, namely $U_{4,1}$ and $U_{5,1}$, correspond
to the superconducting (SC) sector, whereas the remaining components
$U_{p,1}$ (\(p=1,2,3\)) are associated with the antiferromagnetic (AF) sector.

Indeed, while the $SO(5)$ symmetry naturally emerges at high energies by
unifying magnetism and superconductivity into a single supermultiplet~\cite{Zh97},
it is always explicitly broken in a real crystal. Incorporating the kinematic
anisotropy of the Stiefel model (parameterized by $\lambda$), the chemical potential,
and an optimal interaction potential yields the explicit splitting
\begin{equation}
SO(5)\longrightarrow SO(3)_{AF}\times SO(2)_{SC}.
\end{equation}

The bi-quadratic invariant potential is constructed using the constant $5\times5$
matrix projector of the SC sector $P_{SC}=A_0^\top A_0=\text{diag}(O_3,I_2)$,
the complementary projector of the AF sector $P_{AF}=\text{diag}(I_3,O_2)$,
and the column selector $P_1$:
\begin{eqnarray}
&&
W_{\text{int}}=-\frac{h_0}{2}\,W_{AF}
-\frac{g_0}{2}\,W_{SC}-\frac{w}{2}\,W_{AF}\,W_{SC};
\\
&&
W_{R}\equiv\Tr\big(P_1^\top U^\top P_{R}UP_1\big),\quad
R=AF,SC.
\nonumber
\end{eqnarray}
The strengths of the interactions are determined by three
couplings: $g_0$, $h_0$, and $w$.
Only attractive exchange interaction between sectors at $w>0$
may lead to tetra\-cri\-ti\-cality~\cite{Hu01}.

Thus, the total Lagrangian density becomes
\begin{equation}\label{tLag}
\mathcal{L}[U]=\mathcal{L}_{\text{St}}[U]+\mathcal{L}_\text{gauge}+W_{\text{int}}.
\end{equation}

From the Euclidean action (\ref{act}), we compute the partition function
in the mean-field approximation (MFA):
\begin{equation}\label{PF}
\mathcal{Z}=\Tr\rme^{-\beta\hat{H}}=\int\mathcal{D}U\,\exp\left(-S[U]\right).
\end{equation}

A key physical motivation for utilizing the $SO(5)/SO(2)$ Stiefel manifold instead of
the standard symmetric Grassmannian $SO(5)/[SO(3) \times SO(2)]$ lies in its capacity
to naturally accommodate the intrinsic electron-hole asymmetry observed in
high-temperature superconductors~\cite{Hirsch,Ghosh}.
In the conventional symmetric Grassmannian approach,
the antiferromagnetic (AF) $SO(3)$ and superconducting (SC) $SO(2)$ sectors enter
the coset geometry on a completely equivalent footing. Consequently, the resulting
Ricci flow and the one-loop expansion generate a phase diagram that remains
mirror-symmetric under the inversion of the chemical potential ($\mu_e \to -\mu_e$),
failing to replicate the stark contrast between hole- and electron-doped conductors.

In contrast, the Stiefel manifold $SO(5)/SO(2)$ structurally breaks this artificial
equivalence from the outset. Geometrically, this manifests through two distinct mechanisms.

The purely Stiefel metric naturally hosts the renormalization group (RG) anisotropy
$\lambda$, which dictates a splitting between the fluctuations
of the magnetic magnons ($\omega$) and the superconducting modes ($F$).
The stable infrared fixed point at $\lambda_-\simeq0.0955$ (see, \cite{GN25})
inherently softens the anisotropy $\lambda$ in the low-energy limit.
		
Second, within the Matsubara framework~\cite{Matsu}, the chemical potential couples linearly to
the charge density operator $Q$, which is generated entirely by the Grassmannian
fluctuations. It is expected that, for hole doping ($\mu_e > 0$),
the combined effect of the reduced anisotropy $\lambda_-$ and the holonomic
constraint $U^\top U = I_3$ suppresses the AF order rapidly, yielding a broad
tetracritical coexistence region (the spin-bag phase). Conversely, for electron
doping ($\mu_e < 0$), the sign inversion of this fluctuation-driven coupling shifts
the effective phase interaction toward a repulsive regime. This stabilizes the AF
boundary to significantly higher doping levels and pinches the SC dome into a narrow
window, potentially driving the phase intersection from a tetracritical to
a bicritical regime.

Hence, by retaining the $SO(3)$ spin-rotation group in the fiber-bundle kinematics,
the Stiefel generalization of Zhang's model naturally captures an asymmetric global
phase diagram within a purely geometric framework.

\section{Effective Lagrangian}

Let us consider the possibility of accounting for
two phenomena within the one model, simplifying the description
as much as necessary. We restrict ourselves to accounting for
the quadratic contributions of quantum fluctuations $V$ against a given background:
\begin{equation}
U_0=\left(
\begin{array}{ccc}
\cos{\theta} & 0 & 0 \\
0 & 1 & 0 \\
0 & 0 & \cos{\alpha} \\
\sin{\theta} & 0 & 0 \\
0 & 0 & \sin{\alpha}
\end{array}
\right).
\end{equation}

The covariant background field formalism accounts for the geometric structure
of the manifold as follows. Two points on the Stiefel manifold, $U$ and $U_0$,
are related through the normal coordinates $V$, which lie in the tangent space
at $U_0$ and satisfy $U_0^\top V+V^\top U_0=0$, via
\begin{equation}\label{UU}
U=U_0+V-\frac{1}{2!}\,\Gamma_0(V,V)-\ldots,
\end{equation}
where $\Gamma_0(V,V)=U_0(V^\top V)+2(1-\lambda)\Pi_0VV^\top U_0$
is the Christoffel function~\cite{GN25}, and $\Pi_0=I_5-U_0U^\top_0$.

Parametrizing $V(\tau,x)=U_0\omega(\tau,x)+\Pi_0F(\tau,x)$,
we retain only the four nonzero fields $\vec{s}=(s_1,s_2)$,
$\vec{f}=(f_1,f_4)$:
\begin{equation}
\omega=\left(
\begin{array}{rrr}
0 & s_1 & 0 \\
-s_1 & 0 & s_2 \\
0 & -s_2 & 0
\end{array}
\right), \ \
F=\left(
\begin{array}{ccc}
\ & O_3 & \ \\
f_1\sec{\theta} & 0 & 0 \\
f_4\sec{\alpha} & 0 & 0
\end{array}
\right).
\end{equation}

Keeping the quadratic part of the Lagrangian yields
\begin{equation}
\mathcal{L}=\lambda\,\chi\big(\partial_\mu\vec{s}\big)^2
+\frac{\chi}{2}\big(\partial_\mu\vec{f}\,\big)^2
-\rmi\chi\mu_e Q
+W_\text{int}+W_\text{vac},
\end{equation}
where
\begin{eqnarray}
Q&=&\big(f_4\partial_0f_1-f_1\partial_0f_4\big)\cos{\theta}\cos{\alpha},
\\
W_\text{int}&=&\frac{w}{2}\, f_1^2 \sin^2{(2\theta)}+\frac{1-\lambda}{2}\chi\mu_e^2\sin^2{\alpha}\times
\nonumber\\
&&
\times\left[f_1^2\cos{(2\theta)}
+\big(f_4^2-s_1^2\big)\sin^2{\theta}\right]-
\nonumber\\
&&-\frac{1}{2}\left[g_0-h_0+w\cos{(2\theta)}+\chi\mu_e^2\right]\times
\\
&&\times\left[f_1^2\cos{(2\theta)}+f_4^2\big(\cos^2\theta-\sin^2\alpha\big)-\right.
\nonumber\\
&&
\left.-s_1^2\sin^2\theta\right].
\nonumber
\end{eqnarray}

The classical mean field potential $W_\text{vac}=\mathcal{L}[U_0]$ is
\begin{eqnarray}
W_\text{vac}&=&-\frac{g_0+\chi\mu_e^2}{2}\sin^2\theta
+\frac{1-\lambda}{2}\chi\mu_e^2\sin^2{\alpha}\sin^2{\theta}-
\nonumber\\
&&-\frac{h_0}{2}\cos^2\theta
-\frac{w}{2}\cos^2\theta \sin^2\theta.
\end{eqnarray}

Mapping the background $U_0$ via an $SO(5)$ isometry to the origin
($\theta=\alpha=0$), identified with the laboratory reference frame,
it is convenient to express the superspin $\vec{n}=\vec{u}_1$ of
the Stiefel field $U=(\vec{u}_1, \vec{u}_2, \vec{u}_3)$ in this frame:
\begin{equation}
\vec{n}^\top=\left(1-\frac{1}{2}\left(s_1^2+f_1^2+f_4^2\right),
-s_1, 0, f_1, f_4\right).
\end{equation}
One has that $|\vec{n}|=1$ in the quadratic approximation.

Having mathematically parametrized the subsystems in accordance with
the desired symmetries, we must now map the model's fields and parameters
onto physically meaningful quantities. This requires ensuring
the correct numbers of Goldstone and Higgs modes, specifying the interactions,
and enforcing quantum-mechanical time evolution
rather than a relativistic field one.

Defining new couplings $a$ and $b$ along with the Stiefel background
fields $\mathcal{N}_1$ and $\mathcal{N}_2$,
\begin{eqnarray}
&&
a\equiv \frac{g_0+w-h_0}{\chi\mu_e^2},\quad
b\equiv \frac{2w}{\chi\mu_e^2},
\\
&&
\mathcal{N}_1\equiv\sin^2{\theta},\quad
\mathcal{N}_2\equiv\sin^2{\alpha},
\end{eqnarray}
we extract the Lagrangian density $\mathcal{L}_{AF}$ of the AF sector:
\begin{eqnarray}
&&
\mathcal{L}_{AF}=\lambda\chi\big[(\partial_\mu s_1)^2+m_s^2s_1^2\big]+\lambda\chi(\partial_\mu s_2)^2,
\\
&&
m^2_s\equiv\mu_e^2\,\frac{\mathcal{N}_1}{2\lambda}\left[1+a-b\,\mathcal{N}_1-(1-\lambda)\mathcal{N}_2\right].
\label{pms}
\end{eqnarray}
The geometric ``mass'' $m_s$ acts as an activation energy (spin gap)
for the magnon $s_1$ mode, suppressing its thermal excitation at
$T\ll m_s$. In terms of the N\'eel AF state, a finite $m_s$ reflects
the loss of long-range order.

The next step is to transform the contribution of the fields $f_1$
and $f_4$ into the contribution of the Bose-condensate of Cooper pairs in
the SC sector in terms of the complex wave function $\Psi$:
\begin{equation}\label{LSC}
\mathcal{L}_{SC}=\overline{\Psi}\partial_0\Psi
+\frac{1}{2M}\big|\nabla\Psi\big|^2
+\nu|\Psi|^2+\frac{\nu}{2}\left(\Psi^2+\overline{\Psi}^2\right),
\end{equation}
where $\overline{\Psi}$ is a complex conjugate of $\Psi$.

To achieve this, we should discard the terms $(\partial_0f_1)^2$
and $(\partial_0f_4)^2$ in the Lagrangian density according
to \cite{Zh04}. Combining the $f$-fields, the complex wave function
reads
\begin{equation}\label{psi}
\Psi(x,\tau)=\sqrt{\chi M}\,\big(f_1+\rmi f_4\big),
\end{equation}
where the mass,
\begin{equation}\label{pM}
M\equiv\mu_e\sqrt{(1-\mathcal{N}_1)(1-\mathcal{N}_2)},
\end{equation}
is valid for $\mu_e>0$, which corresponds to hole doping.

Then the time evolution term associated with the charge $Q$
reduces to
\begin{equation}
\overline{\Psi}\partial_0\Psi=-\rmi\chi M\big(f_4\partial_0f_1-f_1\partial_0f_4\big),
\end{equation}
by omitting the derivative $\partial_0\big(f_1^2+f_4^2)$
that disappears in the action integral over $\tau$,
since $f_a(x,0)=f_a(x,\beta)$.

Note that the field complexification (\ref{psi}) gives rise to an
imaginary Jacobian in the path integral (\ref{PF}). This imaginary
factor is automatically compensated for later, since the integration
measure is initially real.

In the quadratic approximation, there are two kinds of an interaction:
\begin{eqnarray}
&&\hspace*{-4mm}
2\chi M f_1^2=|\Psi|^2+\frac{1}{2}\left(\Psi^2+\overline{\Psi}^2\right),
\\
&&\hspace*{-4mm}
2\chi M f_4^2=|\Psi|^2-\frac{1}{2}\left(\Psi^2+\overline{\Psi}^2\right).
\end{eqnarray}
The first expression describes repulsion, while the second reflects attraction.
Physically conditioned repulsion requires the coefficient at $f_4^2$
to vanish. This is consistent with the presence of a Goldstone mode in
the condensate. Therefore, we impose the constraint $\mathcal{C}=0$  upon the quantity
\begin{equation}\label{BEcon}
\mathcal{C}\equiv(1-\lambda)\,\mathcal{N}_1\mathcal{N}_2
-(1-\mathcal{N}_1-\mathcal{N}_2)\,(1+a-b\,\mathcal{N}_1).
\end{equation}

Similarly collecting the terms by $f_1^2$, we define the parameter $\nu$ in (\ref{LSC}):
\begin{eqnarray}
\nu&=&\mu_e\,\frac{b}{2}\,\mathcal{N}_1\sqrt{\frac{1-\mathcal{N}_1}{1-\mathcal{N}_2}}-
\nonumber\\
&&
-\mu_e\,\frac{(1-2\mathcal{N}_1)[1+a-b\,\mathcal{N}_1-(1-\lambda)\mathcal{N}_2]}
{4\sqrt{1-\mathcal{N}_1}\sqrt{1-\mathcal{N}_2}}.
\label{pnu}
\end{eqnarray}

Combining the contributions, the effective Lagrangian density of the model
within the MFA takes the form
\begin{equation}
\mathcal{L}_\text{eff}=\mathcal{L}_{AF}+\mathcal{L}_{SC}
+W_\text{vac},
\end{equation}
which serves as the starting point for developing the thermodynamics by
evaluating the Gaussian partition function (\ref{PF}).

\section{Melting of the Stiefel Condensate}

Setting $\chi=1$ and omitting the contribution of the Goldstone field $s_2$
for simplicity, we arrive at the essential part of the free energy per unit volume:
\begin{eqnarray}
&&\hspace*{-3.5mm}
f=\frac{T}{2\pi^2}\int_0^\infty\rmd k\,k^2
\ln{\left[\left(1-\rme^{-\beta E_k}\right)
\left(1-\rme^{-\beta\sqrt{k^2+m_s^2}}\right)\right]}\text{--}
\nonumber\\
&&\hspace*{3mm}
-\frac{\mu_e^2}{2}\left[1+a-(1-\lambda)\mathcal{N}_2\right]\mathcal{N}_1
+\mu_e^2\,\frac{b}{4}\mathcal{N}_1^2,
\end{eqnarray}
where $E_k=\sqrt{\varepsilon_k(\varepsilon_k+2\nu)}$ with
$\varepsilon_k=k^2/(2M)$, and the masses $m_s$, $M$, and $\nu$ are
defined geometrically as before,  see (\ref{pms}), (\ref{pM}), (\ref{pnu}).
We recall that $\lambda\simeq0.0955$ for $SO(5)/SO(2)$ \cite{GN25}.

Requiring $\mathcal{C}=0$, we immediately obtain that
\begin{equation}
\mathcal{N}_2=Z(\mathcal{N}_1),\ \ \
Z(\mathcal{N}_1)\equiv\frac{(1-\mathcal{N}_1)(1+a-b\,\mathcal{N}_1)}{1+a-b\,\mathcal{N}_1+(1-\lambda)\mathcal{N}_1}.
\end{equation}

By naturally cutting off the negative values of  $m_s^2$ and $\nu$,
and replacing them with zero, the remaining
dependence of their positive parts on $\mathcal{N}_1$ looks
like a dome.  With definite $A_{AF}, A_{SC}$, we can present 
them in the form
%
\begin{eqnarray}
&&\widetilde{m}_s^2=A_{AF}\big(\mathcal{N}_1-\mathcal{N}_{\min}^{AF}\big)
\big(\mathcal{N}_{\max}^{AF}-\mathcal{N}_1\big),
\label{ma1}\\
&&M\widetilde{\nu}=A_{SC}\big(\mathcal{N}_1-\mathcal{N}_{\min}^{SC}\big)
\big(\mathcal{N}_{\max}^{SC}-\mathcal{N}_1\big),
\label{ma2}
\end{eqnarray}
for $\mathcal{N}_1\in\big[\mathcal{N}_{\min}^{AF};\mathcal{N}_{\max}^{AF}\big]$
and $\mathcal{N}_1\in\big[\mathcal{N}_{\min}^{SC};\mathcal{N}_{\max}^{SC}\big]$,
respectively. For other values of $\mathcal{N}_1$ we set
$\widetilde{m}_s^2=M\widetilde{\nu}=0$.

This means that the four parameters $\mathcal{N}_{{\min},\,{\max}}^{AF,\,SC}$
determine the points of second-order phase transitions when the masses vanish.

By construction, the saddle point of the potential $W_\text{vac}$,
that is, the free energy $f$ at $T=0$, is located near $\mathcal{N}_1=0$,
and the minimum of $W_\text{vac}$ is near $\mathcal{N}_1=1$.
This is fulfilled when $b-a=1$ and reflects a spontaneous symmetry
breaking, which allows us to identify a Stiefel condensate--though this
serves merely as a convenient analogy. In fact, the ``condensate''
$\mathcal{N}_1$ never vanishes completely as the temperature $T$ increases.

To obtain expressions (\ref{ma1})--(\ref{ma2}), it is necessary to expand
the initial expressions of $m_s^2$ and $M\nu$ in the vicinity of
$\mathcal{N}_1=1$, limiting ourselves to a quadratic approximation in
$\delta\mathcal{N}_1=\mathcal{N}_1-1$.
The resulting expressions are rather cumbersome, so we omit their explicit
form.

\begin{figure}[t!]
\includegraphics[width=85mm]{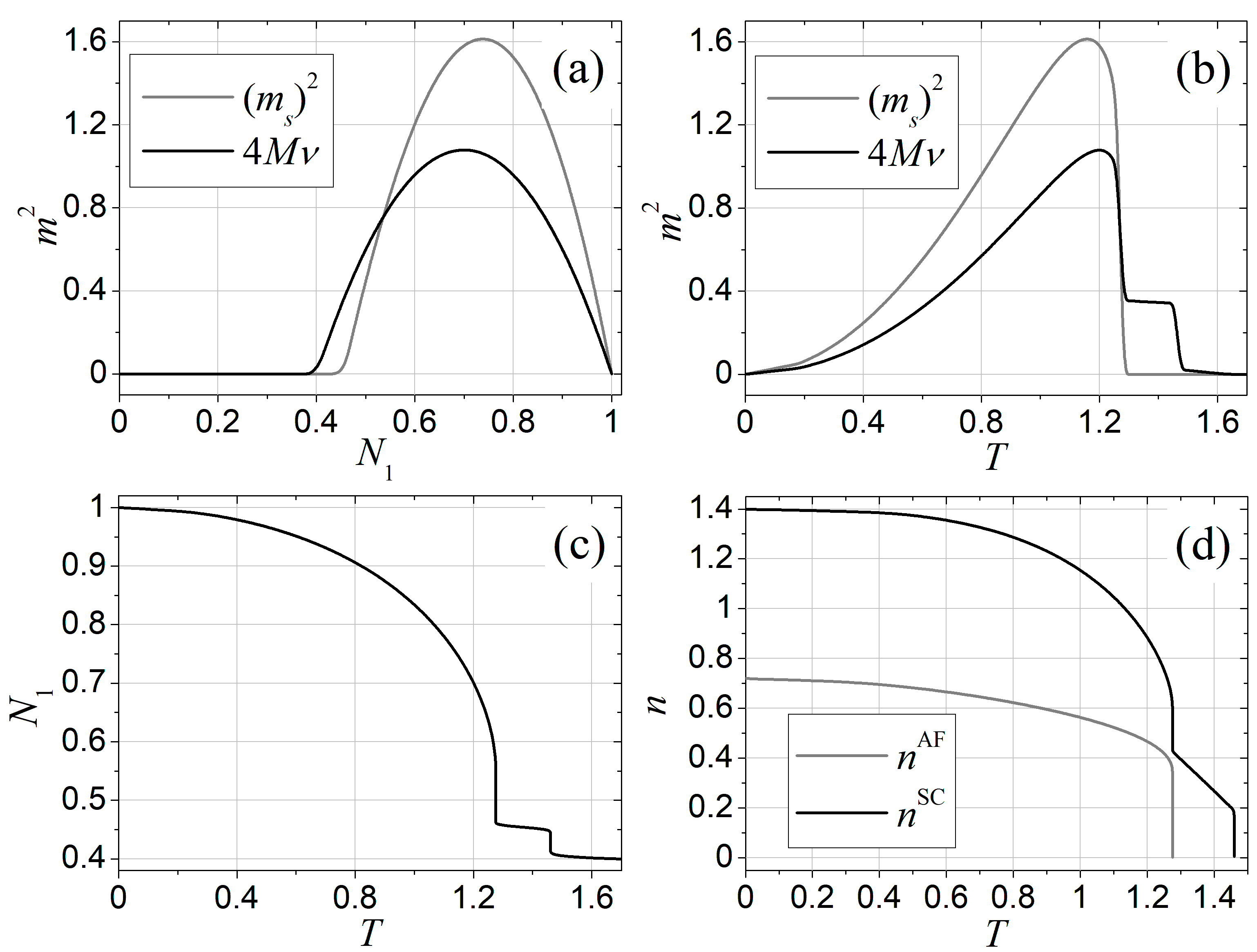} 
\caption{\label{fig1}Characteristics of the model with $\mathcal{N}_{\min}^{SC}=0.4$
and $\mathcal{N}_{\min}^{AF}=0.45$, as shown in Panel (a), at $a=-0.85$, $b=0.15$,
$\mu_e=4$. There are two critical temperatures: $T_{c1}=1.28$ and $T_{c2}=1.45$.
The simultaneous participation of two sectors AF and SC in the first
transition may indicate tetracriticality at $T=1.28$, when $n^{AF}\simeq n^{SC}$
in (d). Metastable sections in the temperature range $T=1.28-1.45$ and $T=1.45-1.7$
are also presented.}
\end{figure}

Here we focus on considering the case $\mathcal{N}_{\min}^{SC}<\mathcal{N}_{\min}^{AF}$,
while $\mathcal{N}_{\max}^{SC}=\mathcal{N}_{\max}^{AF}=1$, see Fig.~\ref{fig1}a.
This means that the SC state can coexist with the AF state and compete with it,
or it can exist independently.

Our goal is to study the dynamics of $\mathcal{N}_1(T)\in\big[\mathcal{N}_c;1\big]$, where
$\mathcal{N}_c=\min{(\mathcal{N}_{\min}^{SC},\mathcal{N}_{\min}^{AF})}$,
at the fixed parameters $a$, $b$, and $\mu_e$. When choosing the values of
parameters, we turn to realistic physical situations when
\begin{equation}
(\nu)_{\max}<(m_s)_{\max}<(M)_{\max}.
\end{equation}
We set a sufficiently large $\mu_e \sim 4$ and thus
a low density of doped particles (holes).

The thermodynamics of the model are governed by the equations:
\begin{equation}
\frac{\rmd f}{\rmd\mathcal{N}_1}=
\frac{\partial f}{\partial\mathcal{N}_1}+\frac{\partial Z(\mathcal{N}_1)}{\partial\mathcal{N}_1}
\frac{\partial f}{\partial\mathcal{N}_2}=0,\qquad
\frac{\rmd^2 f}{\rmd\mathcal{N}_1^2}\geq0.
\end{equation}
Temperature drives the system along a self-consistent trajectory $\mathcal{N}_1(T)$
until geometrically defined massless surfaces are crossed.

By construction, the critical temperature $T_c$, when the all excitations become
massless, is determined from the equation $\rmd f/\rmd\mathcal{N}_1=0$ at the minimum
value $\mathcal{N}_1=\mathcal{N}_c$. On the other hand, the maximum of $\mathcal{N}_1$
is attained, strictly speaking, at the value that minimizes $W_\text{vac}$.

Once non-smooth $\mathcal{N}_1(T)$ is determined, as shown in Fig.~\ref{fig1}c,
the temperature dependence of the masses in the model is recovered by substituting it
into (\ref{ma1})--(\ref{ma2}), which yields the curves plotted in Fig.~\ref{fig1}b.

To analyze the situation in Fig.~\ref{fig1},
we introduce the particle number densities:
\begin{eqnarray}
&&\hspace*{-4mm}
n^{AF}(T)=n^{AF}_c-
\nonumber\\
&&\hspace*{10mm}
-\frac{1}{4\pi^2\lambda\chi}
\int_0^\infty\frac{k^2\rmd k}{\sqrt{{\bf k}^2+m_s^2}}\frac{1}{\rme^{\beta\sqrt{{\bf k}^2+m_s^2}}-1},
\\
&&\hspace*{-4mm}
n^{SC}(T)=n^{SC}_c-\int_0^\infty\frac{k^2\rmd k}{2\pi^2}
\frac{\varepsilon_{\bf k}+\nu}{E_{\bf k}}\frac{1}{\rme^{\beta E_{\bf k}}-1},
\\
&&\hspace*{-4mm}
n^{AF}_c=\frac{T_{c1}^2}{24\lambda},\qquad
n^{SC}_c=\zeta\left(\frac{3}{2}\right)\,\frac{(M_*T_{c2})^{3/2}}{(2\pi)^{3/2}},
\end{eqnarray}
where $\zeta(2)=\pi^2/6$ was substituted into $n^{AF}_c$,
$M_*=2.9$ is the mass $M$ calculated at $T=T_{c2}$.
It turns out that the maximum values of densities at $T=0$
are approximately related as
$n^{SC}_c\simeq 2n^{AF}_c$, see Fig.~\ref{fig1}d.

If the apparent lack of contact between the two curves in Fig.~\ref{fig1}d
is attributed merely to numerical inaccuracy or a heuristic choice of parameters,
the actual contact point $(n_*\simeq0.4,T_*\simeq1.28)$ divides the $(n,T)$
phase diagram into four regions and thus represents a tetracritical point.
Its existence can be justified by the necessary conditions $b>0$ and $b<|a|$,
adopted from the vector model discussed in \cite{Zh97,Hu01,Zh04}.
However, the diagrams presented here differ from those in \cite{Zh97,Hu01,Zh04}
in the choice of quantities.

\section{Discussion}


The possibility of applying the NLSM with fields valued in
the real Stiefel manifold  $SO(5)/SO(2)$ to the description of
competing antiferromagnetism and superconductivity has been studied.
We have confirmed that the Stiefel model, due to the anisotropy of its
 self-interaction, provides a plausible mathematical framework able
to naturally capture the tetracritical phase portrait, which may be characteristic for some
high-temperature superconductors, within a  self-consistent picture.  

The quasiparticle masses  corresponding to antiferromagnetism and superconductivity
have been obtained within the mean-field approximation and applied to characterize the symmetry
breaking (full or partial) and to describe the emerging phases. Our analysis implies the existence
of a mixed phase where the two orders coexist, which is consistent with the results of Zhang's
unified superspin model~\cite{Zh97}. The determined sign of the charge carriers is in agreement
with the observation that in high-temperature superconductors the conductivity has a hole-type
character~\cite{Hirsch,Ghosh}.

This study  provides a playground  
for future theoretical development of  (essential part of) a model
of high-temperature superconductivity using Stiefel manifold geometry as an
appropriate target space for a nonlinear sigma model, allowing certain observed
phenomena to be described  based on the extensive and efficient
use of its intrinsic geometric structure.

To this end, it would be valuable to elaborate specific applications of more general
Stiefel NLSMs with the goal of modeling (the coexistence of)
competing Anderson localization~\cite{Hough} and superconductivity~\cite{Malavi}.

\vskip3mm {
\it A.M.G.\,\,and Yu.Yu.L.\,\,acknowledge the support from National Science Foundation
of Ukraine within the project 2025.07/0335.\ \
\it A.V.N.\,\,acknowledges support from the National Academy of Sciences of Ukraine
by its project No.\,0122U000888.}


\end{document}